\documentclass[10pt,prb,aps,twocolumn,superscriptaddress]{revtex4-2}
\usepackage{amsmath,amssymb,bm,booktabs,graphicx}
\usepackage{txfonts}
\usepackage{tikz}
\usetikzlibrary{arrows.meta,shapes.geometric}
\allowdisplaybreaks[4]
\usepackage[colorlinks=true,linkcolor=blue,citecolor=blue,urlcolor=blue,bookmarksnumbered=true]{hyperref}
\hypersetup{
  pdftitle={Symmetry Selection Rules for Atomic-Scale Josephson Tunneling in Unconventional Superconductors},
  pdfauthor={Jiong Mei, Yu-Jie Sun, Kun Jiang}
}

\begin{document}

\title{Symmetry Selection Rules for Atomic-Scale Josephson Tunneling in Unconventional Superconductors}

\author{Jiong Mei}
\affiliation{Department of Physics, The Hong Kong University of Science and Technology,\\ Clear Water Bay, Kowloon 999077, Hong Kong, China}

\author{Yu-Jie Sun}
\email{sunyj@sustech.edu.cn}
\affiliation{State Key Laboratory of Quantum Functional Materials, Department of Physics,\\Guangdong Provincial Key Laboratory of Topological Matter, \\ Guangdong Basic Research Center of Excellence for Quantum Science and, \\ Center for Advanced Light Source, Southern University of Science and Technology (SUSTech), Shenzhen 518055, China}
\affiliation{Quantum Science Center of Guangdong-Hong Kong-Macao Greater Bay Area, Shenzhen 518055, China}

\author{Kun Jiang}
\email{jiangkun@iphy.ac.cn}
\affiliation{Beijing National Laboratory for Condensed Matter Physics and Institute of Physics, Chinese Academy of Sciences, Beijing 100190, China}
\affiliation{School of Physical Sciences, University of Chinese Academy of Sciences, Beijing 100190, China}

\begin{abstract}
Atomic-scale Josephson scanning tunneling microscopy provides a phase-sensitive probe of unconventional superconducting pairing symmetry. Here, we establish a general theoretical framework for understanding how crystal and spin symmetries constrain the spatial distribution and harmonic content of Josephson tunneling. We derive symmetry selection rules that determine which Josephson harmonics are forbidden at high-symmetry positions, leading to symmetry-enforced nodal lines and isolated zeros in atomic-scale Josephson patterns. Applying these rules to spin-singlet superconductors on square and honeycomb lattices, we demonstrate how distinct pairing representations, including their orbital and sublattice structures, produce characteristic spatial patterns. For spin-triplet superconductors, spin conservation imposes additional constraints that can suppress odd Josephson harmonics or eliminate the Josephson response entirely, while permitting higher-harmonic tunneling in certain pairing states. Spin--orbit coupling modifies these constraints through combined spin--spatial symmetries, allowing otherwise forbidden Josephson processes. Our results establish the spatial structure and harmonic content of atomic-scale Josephson tunneling as complementary, phase-sensitive signatures for identifying unconventional superconducting pairing symmetries.
\end{abstract}
\maketitle
\makeatletter
\addtocontents{toc}{\string\tocdepth@munge}
\makeatother

Identifying the symmetry of the superconducting order parameter is essential for understanding unconventional superconductivity, where Cooper pairs can exhibit nontrivial momentum, orbital, and spin structures ~\cite{Volovik1985,Sigrist1991}. Angle-resolved photoemission spectroscopy (ARPES) and scanning tunneling microscopy (STM) provide detailed information about the superconducting quasiparticle gap~\cite{Damascelli2003,Fischer2007,Xiang2022}, and the energy dependence and symmetry of spatially resolved tunneling spectra can distinguish different electronic modulations~\cite{Podolsky2003,Chen2004}. However, these probes generally cannot directly resolve the relative phase of the order parameter. Phase-sensitive Josephson measurements offer a powerful approach to overcoming this limitation, as exemplified by the identification of $d_{x^2-y^2}$-wave pairing in cuprate superconductors ~\cite{Wollman1993,Tsuei1994,VanHarlingen1995,TsueiKirtley2000}. However, conventional Josephson junctions typically probe superconducting interference over extended interfaces, leaving the manifestation of pairing symmetry at the atomic scale largely unexplored. Atomic-resolution Josephson scanning tunneling microscopy (JSTM) opens a new opportunity to investigate how the internal symmetry of the superconducting order parameter is reflected in the spatial structure of the Josephson tunneling response \cite{Pan1998,Smakov2001,Naaman2001}.

Recent advances in Josephson scanning tunneling microscopy have enabled the measurement of Cooper-pair tunneling with atomic-scale spatial resolution, providing a powerful probe of the local superconducting condensate. JSTM has been employed to investigate impurity-induced modifications of superconducting pairing~\cite{Randeria2016}, spatial inhomogeneity of the superfluid density~\cite{Cho2019}, and frustrated Josephson coupling between multiple superconducting condensates~\cite{Sharma2025}. More recently, atomic-resolution JSTM has been extended to probing superconducting pairing symmetry, providing phase-sensitive evidence for $d_{x^2-y^2}$-wave pairing in monolayer FeSe and Fe(Te,Se), as well as Pb-substituted Bi$_{2-x}$Pb$_x$Sr$_2$CaCu$_2$O$_{8+\delta}$ and Bi$_{2-x}$Pb$_x$Sr$_2$Ca$_2$Cu$_3$O$_{10+\delta}$~\cite{Li2026,Wei2026,Yao2026,Liang2026,Mei2026}. These developments demonstrate that atomic-scale Josephson tunneling patterns can encode the internal phase structure of unconventional superconducting order parameters, motivating a systematic understanding of how symmetry constrains their spatial distributions.

Previous theoretical studies have shown that Josephson tunneling can probe the sign-changing structure of unconventional superconducting order parameters through coherent interference between different tunneling channels~\cite{Smakov2001,Choubey2024}. However, a fundamental question remains: which features of atomic-scale Josephson patterns are universally enforced by symmetry, rather than determined by microscopic details of the tunneling junction? At positions invariant under a crystal symmetry operation, the transformation properties of the superconducting order parameter can impose selection rules that forbid certain Josephson harmonics, leading to symmetry-enforced zeros in the spatial tunneling pattern. Beyond crystal symmetry, spin conservation can further constrain Josephson tunneling between singlet and triplet superconductors, while spin--orbit coupling (SOC) may modify these constraints~\cite{Asano2003}. A unified theoretical framework incorporating crystal and spin symmetries is therefore essential for understanding the spatial structure and harmonic content of atomic-scale Josephson tunneling and for distinguishing competing unconventional pairing states.

In this work, we establish a general symmetry-based framework for understanding atomic-scale Josephson tunneling patterns in unconventional superconductors. We derive selection rules that determine which Josephson harmonics are forbidden at spatial positions invariant under crystal symmetry operations, independent of microscopic tunneling details. Applying these rules to square and honeycomb lattices, we identify symmetry-enforced nodal lines and isolated zeros in the Josephson patterns of various singlet pairing states. We further extend the analysis to triplet superconductors, where spin conservation imposes additional constraints on the allowed Josephson harmonics and can suppress the first harmonic in favor of higher-order pair tunneling. We also investigate how spin--orbit coupling modifies these selection rules and restores otherwise forbidden Josephson processes. Together, our results demonstrate that the spatial distribution and harmonic content of atomic-scale Josephson tunneling provide complementary, phase-sensitive constraints on unconventional superconducting pairing symmetry.

\section{Symmetry Selection Rules for Josephson Tunneling}
To establish the connection between superconducting pairing symmetry and atomic-scale Josephson tunneling patterns, we begin with a local tunneling description of the junction. We consider a conventional spin-singlet $s$-wave superconducting STM tip coupled to an unconventional superconductor. The tip is described by a single coherent tunneling mode that couples to the Wannier orbitals $w_i$ of the sample through real, spin-independent tunneling amplitudes $W_i(\mathbf r)$, where $\mathbf r$ denotes the tip position. A key quantity characterizing the local pair-tunneling response is the projected anomalous Green function
\begin{equation}\label{eq:contact}
F_c(\mathbf r,i\omega_m)
=
\sum_{ij}W_i(\mathbf r)
F_{ij}(i\omega_m)
W_j(\mathbf r),
\end{equation}
where $F_{ij}(i\omega_m)$ is the spin-matrix anomalous Green function between Wannier orbitals $i$ and $j$. Because the tunneling amplitudes depend on the tip position, contributions from different orbitals interfere coherently, allowing the Josephson response to exhibit spatial variations within a unit cell even when the superconducting order parameter is spatially uniform. The Supplemental Material specifies the lattice Hamiltonians, pair potentials, and tunneling model used for the maps~\cite{SuppMat}.

For a superconducting phase difference $\phi$ between the tip and sample, separating out the phase-independent background $\Omega_0(\mathbf r)$ of the total junction free energy $\Omega(\mathbf r,\phi)$ leaves the phase-dependent Josephson free energy $\Omega_J(\mathbf r,\phi)=\Omega(\mathbf r,\phi)-\Omega_0(\mathbf r)$, which can be expanded in harmonics starting at $n=1$ as
\begin{equation}\label{eq:omega-main}
\Omega_J(\mathbf r,\phi)
=
-\sum_{n=1}^{\infty}
\operatorname{Re}
\left[
J_n(\mathbf r)e^{in\phi}
\right],
\end{equation}
where $J_n(\mathbf r)$ is the complex amplitude of the $n$th Josephson harmonic, while the $n=0$ term $\Omega_0(\mathbf r)$ does not depend on $\phi$ and therefore contributes no Josephson current. The corresponding Josephson current, $I_J(\mathbf r,\phi)=(2e/\hbar)\,\partial_\phi\Omega_J(\mathbf r,\phi)$, is
\begin{equation}\label{eq:current_main}
I_J(\mathbf r,\phi)
=
\frac{2e}{\hbar}
\sum_{n=1}^{\infty}
n\,\operatorname{Im}
\left[
J_n(\mathbf r)e^{in\phi}
\right].
\end{equation}
The first harmonic describes the coherent transfer of a single Cooper pair, while higher harmonics correspond to processes involving multiple Cooper pairs. {In the weak-tunneling regime, the leading first-harmonic amplitude entering the Josephson current in Eq.~\eqref{eq:current_main} is
\begin{equation}\label{eq:j1_main}
J_1(\mathbf r)
=
k_B T\sum_m f_t(\omega_m)\,
\operatorname{Tr}_{\mathrm{spin}}\!\left[F_c(\mathbf r,i\omega_m)\,i\sigma_y\right]
+ O(W^4),
\end{equation}
where $f_t(\omega_m)$ is the scalar anomalous Green function of the $s$-wave tip and $\omega_m=(2m+1)\pi k_B T$. Since $F_c \propto W^2$, the first and second harmonics appear at orders $W^2$ and $W^4$, respectively~\cite{SuppMat}.}
While their amplitudes depend on microscopic tunneling processes, the symmetry of the superconducting order parameter imposes fundamental constraints on which harmonics can contribute at a given tip position.

These constraints can be derived directly from the transformation properties of the superconducting order parameter. Consider a unitary symmetry operation $g$ of the normal-state tunneling junction that leaves the tip position $\mathbf r_0$ invariant, $g\mathbf r_0=\mathbf r_0$. For a superconducting order parameter that is an eigenstate of $g$, we have
\begin{equation}
   g:\Delta\longrightarrow\chi_g\Delta,
\end{equation}
where $\chi_g=e^{i\theta_g}$ is the symmetry character of the superconducting order parameter. This condition is automatically satisfied for one-dimensional representations and also applies to multicomponent pairing states that are eigenstates of the chosen symmetry operation.

Since the conventional $s$-wave tip is invariant under the spatial operation, the transformation of the sample order parameter is equivalent to shifting the superconducting phase difference by $\theta_g$. The invariance of the junction free energy therefore requires
\begin{equation}\label{eq:free_energy}
\Omega_J(\mathbf r_0,\phi)=\Omega_J(\mathbf r_0,\phi+\theta_g).
\end{equation}
Substituting the harmonic expansion and equating the Fourier coefficients, we obtain the general selection rule
\begin{equation}\label{eq:selection}
(1-\chi_g^n)J_n(\mathbf r_0)=0.
\end{equation}
This relation establishes a direct connection between the symmetry of the superconducting order parameter and the allowed Josephson harmonics at a given spatial position. In particular, if $\chi_g^n\neq1$, the $n$th Josephson harmonic must vanish at any position invariant under $g$, independent of the microscopic tunneling amplitudes, provided the complete junction preserves the corresponding symmetry.

Several important consequences follow immediately. For a superconducting order parameter that changes sign under a mirror reflection, $\chi_g=-1$, all odd Josephson harmonics are forbidden along the mirror-invariant line, while even harmonics remain symmetry-allowed. This produces symmetry-enforced nodal lines in the first-harmonic Josephson pattern. Similarly, rotational symmetries can enforce isolated zeros at rotation centers. For example, when the order parameter acquires a phase $\chi_g=e^{\pm 2\pi i/3}$ under a threefold rotation, the first and second harmonics vanish at the rotation center, and the third harmonic is the lowest symmetry-allowed contribution.

These results demonstrate that the spatial locations of Josephson zeros and the order of the leading allowed harmonic can be determined directly from symmetry, without requiring detailed knowledge of the electronic band structure or tunneling matrix elements. Although the discussion above focuses on crystal symmetries, the same principle extends to spin rotations and combined spin--spatial transformations whenever they preserve the junction. Table~S3 of the Supplemental Material~\cite{SuppMat} summarizes the resulting selection rules for all pairing states examined below.

\section{Singlet pairing}
We first illustrate the symmetry selection rules through spin-singlet superconductors on square and honeycomb lattices. For a conventional $s$-wave tip coupled to a spin-singlet superconductor, the first Josephson harmonic $J_1(\mathbf r)$ is generally symmetry-allowed and provides the leading tunneling response. Its spatial distribution, however, is constrained by the transformation properties of the superconducting order parameter under crystal symmetries. In particular, mirror reflections and rotations can enforce nodal lines and isolated zeros at high-symmetry positions. We demonstrate these constraints using representative pairing states belonging to different irreducible representations.

\begin{figure}[t]
\includegraphics[width=\columnwidth]{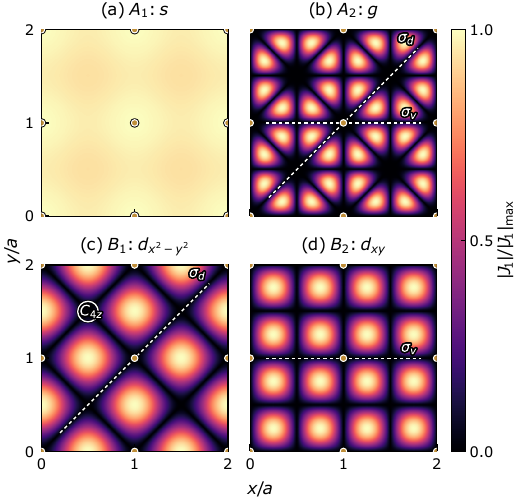}
\caption{First Josephson harmonic for square-lattice singlets without
SOC. Gold circles mark the atoms. The nearest-neighbor distance is $a$.
Each map shows $|J_1|$ divided by its own peak. Dashed segments mark
representative mirror nodes along the axial line $\sigma_v$ ($y=a$)
and the diagonal $\sigma_d$ ($y=x$). The open circle in (c) marks a
plaquette-centered $C_{4z}$ axis.}
\label{fig:square}
\end{figure}

We begin with a single-orbital square lattice possessing $C_{4v}$ point-group symmetry. Its four one-dimensional singlet representations correspond to $s$-wave ($A_1$), $d_{x^2-y^2}$-wave ($B_1$), $d_{xy}$-wave ($B_2$), and $g$-wave ($A_2$) pairing, whose first-harmonic Josephson patterns are shown in Fig.~\ref{fig:square}. For onsite $s$-wave pairing, the order parameter is invariant under all point-group operations, and the Josephson response is nearly uniform without symmetry-enforced nodal lines [Fig.~\ref{fig:square}(a)]. In contrast, the $d_{x^2-y^2}$-wave state changes sign under diagonal mirror reflections, requiring $J_1$ to vanish along the corresponding mirror-invariant lines [Fig.~\ref{fig:square}(c)]. Similarly, the $d_{xy}$-wave state is odd under horizontal and vertical mirror reflections, producing nodal lines along these directions [Fig.~\ref{fig:square}(d)]. Both $d$-wave states also change sign under a fourfold rotation $C_{4z}$, enforcing zeros at lattice sites and plaquette centers~\cite{Choubey2024}. For the $g$-wave state, both sets of mirror reflections reverse the order parameter, resulting in nodal lines along all corresponding mirror-invariant directions [Fig.~\ref{fig:square}(b)]. These distinct patterns follow directly from the symmetry selection rule in Eq.~\eqref{eq:selection}, independent of the microscopic tunneling details.

\begin{figure*}[t]
\includegraphics[width=\textwidth]{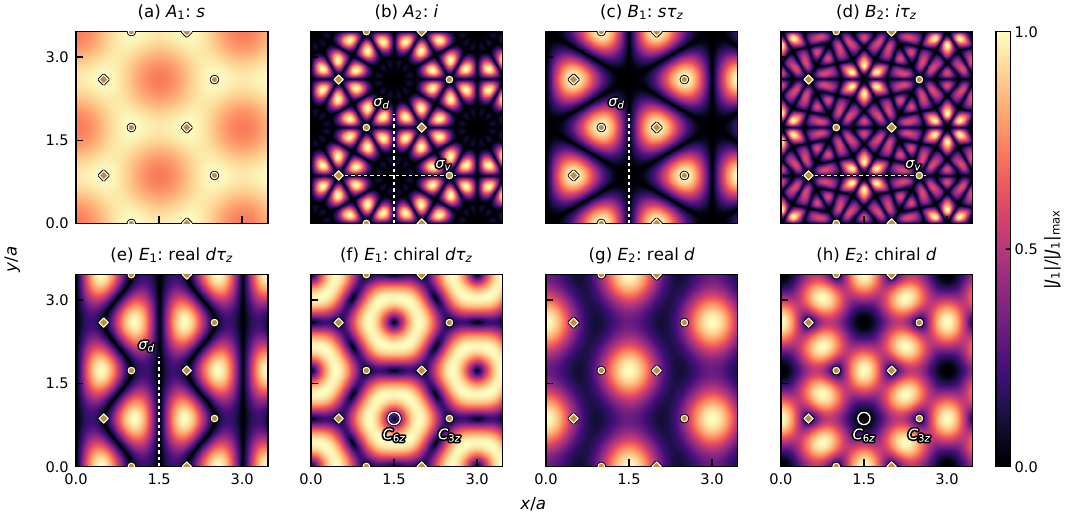}
\caption{First Josephson harmonic for honeycomb singlets without SOC.
Circles and diamonds mark the two sublattices. Onsite pairing has the
same sign on both sublattices in (a) and opposite signs in (c). The
same two sign choices give the $A_2$ and $B_2$ $i$-wave states in (b)
and (d), respectively. Panels (e),(f) and (g),(h) show real and chiral
members of $E_1$ and $E_2$. Dashed segments mark representative mirror
nodes along the vertex-crossing $\sigma_v$ ($y/a=\sqrt{3}/2$) and
the bond-midpoint $\sigma_d$ ($x/a=3/2$) mirrors. In (f) and (h),
$C_{6z}$ and $C_{3z}$ label a hexagon center and an atomic site,
respectively. Each map shows $|J_1|$ divided by its own peak.}
\label{fig:honey}
\end{figure*}

The symmetry constraints become richer on the honeycomb lattice, where the two-sublattice structure introduces additional transformation properties of the superconducting order parameter. We consider representative singlet pairing states belonging to the six irreducible representations of $C_{6v}$, as shown in Fig.~\ref{fig:honey}. For onsite pairing with equal amplitudes and signs on the two sublattices, the order parameter belongs to the fully symmetric $A_1$ representation and produces a finite Josephson response throughout the unit cell [Fig.~\ref{fig:honey}(a)]. In contrast, opposite pairing signs on the two sublattices introduce the factor $\tau_z=\mathrm{diag}(1,-1)$, corresponding to the $B_1$ representation. Since the diagonal mirrors $\sigma_d$ exchange the two sublattices and reverse the sign of the order parameter, Eq.~\eqref{eq:selection} requires $J_1=0$ along these mirror-invariant lines [Fig.~\ref{fig:honey}(c)]. These lines intersect at the hexagon center, where the contributions from the two sublattices cancel. Remarkably, this example demonstrates that symmetry-enforced Josephson zeros can arise even for momentum-independent pairing, through the internal sublattice structure of the superconducting order parameter.

The interplay between orbital and sublattice symmetries is further illustrated by the $A_2$ and $B_2$ $i$-wave pairing states in Figs.~\ref{fig:honey}(b) and (d). These states share the same orbital pairing structure but differ in the relative signs of their pairing amplitudes on the two sublattices. For the $A_2$ state, both sets of mirror reflections reverse the order parameter, enforcing nodal lines along all mirror-invariant directions. For the $B_2$ state, however, the sign reversal of the orbital pairing under $\sigma_d$ is compensated by sublattice exchange, leaving only the vertex mirrors $\sigma_v$ to enforce nodal lines. The resulting Josephson patterns therefore distinguish the two pairing representations through their different mirror transformation properties. Moreover, interference between contributions of opposite signs can strongly suppress the overall Josephson response even away from symmetry-enforced zeros. For the same pairing scale and tunneling parameters, the calculated peak $|J_1|$ of the $A_2$ state is only $2.7\times10^{-6}$ times that of the chiral $E_2$ state shown in Fig.~\ref{fig:honey}(h).

We finally examine the two-dimensional $E_1$ and $E_2$ representations, which support both real and chiral combinations of their order-parameter components. The real states break rotational symmetry and exhibit anisotropic Josephson patterns [Figs.~\ref{fig:honey}(e) and (g)]. For the real $E_1$ state considered here, the order parameter is odd under the vertical $\sigma_d$ reflections, enforcing nodal lines in the first harmonic. By contrast, the real $E_2$ state is even under its preserved mirror operations and exhibits a finite $J_1$ throughout the calculated map. For the chiral states, rotational symmetry imposes additional constraints. Since the order parameter acquires a nontrivial phase under sixfold rotations about the hexagon center and threefold rotations about the lattice sites, Eq.~\eqref{eq:selection} requires $J_1$ to vanish at these rotation centers. Consequently, the chiral $E_1$ and $E_2$ states exhibit isolated zeros surrounded by characteristic rings and lobes, respectively [Figs.~\ref{fig:honey}(f) and (h)]. Reversing the chirality complex-conjugates the Josephson amplitude while leaving its magnitude unchanged in the nonmagnetic junction considered here.

These results demonstrate that the atomic-scale Josephson patterns of spin-singlet superconductors are directly constrained by the crystal symmetry of the pairing state. Mirror reflections and rotations enforce characteristic nodal lines and isolated zeros, while the internal sublattice structure introduces additional symmetry constraints. Although these selection rules determine where the first Josephson harmonic must vanish, its magnitude and detailed spatial distribution depend on microscopic tunneling processes. Beyond crystal symmetry, spin rotations can impose further constraints on the allowed Josephson harmonics, as we discuss next for spin-triplet superconductors.

\section{Triplet pairing}
We next extend the symmetry analysis to spin-triplet superconductors, where spin rotations impose constraints on the Josephson harmonics beyond those arising from crystal symmetry. In the absence of SOC, the normal-state junction is invariant under arbitrary spin rotations. Whenever the triplet $\mathbf{d}$-vector is confined to a single spin plane, a $\pi$ spin rotation about the normal of the plane reverses the order parameter while leaving the spin-singlet $s$-wave tip invariant. For example, $C_{2x}$ reverses an $S_z=0$ triplet state ($\mathbf{d}\parallel\hat{\mathbf{z}}$), whereas $C_{2z}$ reverses an equal-spin state ($\mathbf{d}\perp\hat{\mathbf{z}}$). According to Eq.~\eqref{eq:free_energy}, this sign change forces the
Josephson free energy to be invariant under $\phi\to\phi+\pi$,
forbidding all odd harmonics, $J_{2m+1}(\mathbf{r})=0$, at every tip position. The second harmonic $J_2$, corresponding to coherent transfer of two Cooper pairs, remains symmetry-allowed and can provide the leading Josephson response~\cite{Pals1977,Yip1993,Asano2003}.

An even stronger constraint applies to fully spin-polarized triplet superconductors, where only one equal-spin pairing component, either $\Delta_{\uparrow\uparrow}$ or $\Delta_{\downarrow\downarrow}$, is present. In this case, a continuous spin rotation about the $z$ axis changes the phase of the triplet order parameter while leaving the spin-singlet tip invariant. Consequently, the Josephson free energy must be independent of the superconducting phase difference, enforcing $J_n(\mathbf r)=0$ for all harmonics and tip positions. Physically, spin conservation permits two singlet Cooper pairs to tunnel into two $S_z=0$ triplet pairs or into a combination of opposite equal-spin components, but forbids their transfer into a condensate containing only a single equal-spin component~\cite{Moor2015,Brydon2013}. Thus, spin symmetry can suppress either all odd harmonics or the entire Josephson response, depending on the spin structure of the triplet state.

Even when spin symmetry permits a finite second harmonic, microscopic tunneling interference may impose additional constraints. On a single-orbital square lattice, the anomalous Green function of an odd-parity triplet state is odd under momentum inversion when the normal-state dispersion is even in momentum. For the real, single-mode tunneling contact considered here, contributions from $\mathbf k$ and $-\mathbf k$ cancel exactly, yielding $F_c(\mathbf r,i\omega_m)=0$ and eliminating all Josephson harmonics within this tunneling model. The situation differs on a honeycomb lattice, where inversion exchanges the two sublattices. In this case, an odd-parity triplet state can generate momentum-even contributions to the anomalous Green function with opposite signs on the two sublattices. When the tip couples unequally to these sublattices, the cancellation is lifted, allowing a finite second Josephson harmonic at order $W^4$. This demonstrates that symmetry-allowed harmonics may nevertheless vanish because of the microscopic structure of the tunneling contact.

\begin{figure*}[t]
\begin{minipage}[t]{\columnwidth}
\includegraphics[width=\columnwidth]{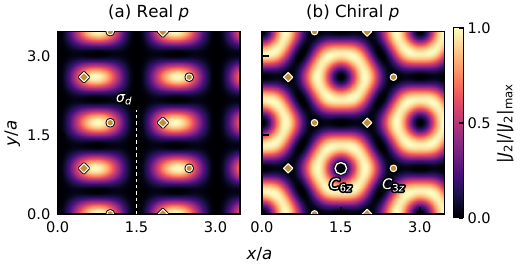}
\caption{Second Josephson harmonic for honeycomb triplets without SOC.
Panel (a) shows $p_x$ pairing and (b) shows $p_x+\mathrm{i}p_y$ pairing.
Both states have the triplet vector along $z$ ($S_z=0$) and belong to the
total $E_1$ representation. Circles and diamonds mark $A$ and $B$ sites.
The dashed segment in (a) marks the vertical $\sigma_d$ mirror.
The labels $C_{6z}$ and $C_{3z}$ in (b) identify a hexagon center and
an atomic site, respectively.
Each map shows $|J_2|$ divided by its own peak.}
\label{fig:triplets}
\end{minipage}\hfill
\begin{minipage}[t]{\columnwidth}
\includegraphics[width=\columnwidth]{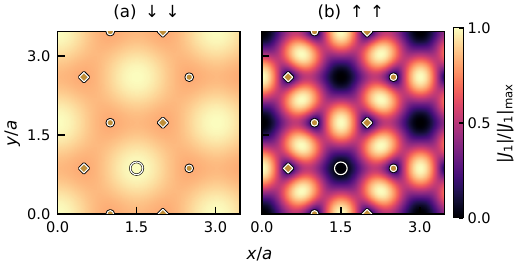}
\caption{First Josephson harmonic for fully polarized $p_x+\mathrm{i}p_y$
honeycomb triplets at Rashba coupling $\lambda=0.01t$. The same orbital
pair potential lies entirely in the $\downarrow\downarrow$ block in (a)
and in the $\uparrow\uparrow$ block in (b). Under joint lattice and spin
operations, (a) contains $A_1$ and $A_2$ components and (b) is chiral
$E_2$. The open circle marks a hexagon center. Filled circles and
diamonds mark $A$ and $B$ sites. Each map shows $|J_1|$ divided by its
own peak. The peak in (a) is about 15 times that in (b).}
\label{fig:soc}
\end{minipage}
\end{figure*}

The resulting atomic-scale second-harmonic Josephson patterns are illustrated in Fig.~\ref{fig:triplets} for real $p_x$-wave and chiral $p_x+ip_y$-wave triplet states on the honeycomb lattice, both with $\mathbf d\parallel z$. Their spatial zeros arise from two distinct levels of symmetry constraint. At zero SOC, purely spatial operations leave spin invariant: the vertical $\sigma_d$ mirror reverses the real $p_x$-wave gap, while bond-centered $C_{2z}$ rotations reverse both $p_x$ and $p_x+ip_y$ ($\chi_g=-1$). Although the contact-independent selection rule in Eq.~\eqref{eq:selection} permits even harmonics when $\chi_g=-1$, an invariant single-mode tip satisfies $F_c(\mathbf r_0,i\omega_m)=0$ at every frequency~\cite{SuppMat}, enforcing symmetry-driven single-mode zeros of $J_2$ along the vertical $\sigma_d$ lines of $p_x$ and at the bond centers of both states. In contrast, for the chiral $p_x+ip_y$ state, $C_{6z}$ about the hexagon center ($\chi_{C_6}=e^{-i\pi/3}$) and $C_{3z}$ about the lattice sites ($\chi_{C_3}=e^{-2i\pi/3}$) satisfy $\chi_g^2\neq 1$, so Eq.~\eqref{eq:selection} directly enforces $J_2=0$ at these rotation centers independently of the microscopic tip structure. Consistently, adding Rashba SOC couples spin and space, induces equal-spin triplet components in $F_c$, and lifts the single-mode vertical-mirror and bond-midpoint zeros, whereas the contact-independent $C_{6z}$ and $C_{3z}$ zeros of the chiral state persist. These results illustrate how spin symmetry determines the allowed Josephson harmonics, while crystal symmetry further constrains their spatial distributions.

The distinction between the first and second Josephson harmonics also provides an experimentally accessible signature through junction-resistance measurements. In the weak-tunneling regime, the inverse normal-state junction resistance scales as $R_J^{-1}\propto W^2$, whereas the first and second harmonics scale as $J_1\propto W^2$ and $J_2\propto W^4$, respectively. In the phase-diffusive regime, the zero-bias pair-tunneling conductance enhancement scales quadratically with the amplitude of the leading harmonic. Consequently, a dominant first harmonic produces $g(0)\propto R_J^{-2}$, whereas a leading second harmonic gives $g(0)\propto R_J^{-4}$~\cite{Naaman2001,Senkpiel2020}. By performing junction-resistance sweeps at different atomic positions, one can determine whether the observed Josephson response is dominated by single- or multiple-Cooper-pair tunneling. In particular, quartic scaling throughout the scan, including away from high-symmetry positions, would provide evidence consistent with triplet pairing in a spin-conserving junction.

Together, these results establish that spin and crystal symmetries impose complementary selection rules on the harmonic content and atomic-scale spatial structure of Josephson tunneling. While spin conservation can globally forbid certain harmonics, spatial symmetries enforce zeros at particular atomic positions. When SOC is present, however, independent spin-rotation symmetry is broken, modifying these constraints and potentially restoring otherwise forbidden Josephson harmonics.

\section{Spin--orbit coupling}

We finally examine how SOC modifies the Josephson selection rules by
coupling spin and spatial degrees of freedom. Because SOC breaks
independent spin-rotation symmetry, it lifts the spin-conservation
constraint that forbids $J_1$ between a singlet tip and a triplet
sample, allowing a finite first harmonic whenever permitted by the
remaining junction symmetries. Crucially, the Josephson response is
still governed by combined spin--spatial transformations, so
Eq.~\eqref{eq:selection} continues to hold with the symmetry character
$\chi_g$ determined by the transformation of the full superconducting
order parameter---including both its orbital and spin structures.

To illustrate this behavior, we consider two fully spin-polarized
chiral $p_x+\mathrm{i}p_y$ triplet states on the honeycomb lattice
with Rashba coupling $\lambda=0.01t$, where $t$ is the nearest-neighbor
hopping. Both states share the same orbital pairing matrix but occupy
opposite spin blocks, $\Delta_{\downarrow\downarrow}$ in
Fig.~\ref{fig:soc}(a) and $\Delta_{\uparrow\uparrow}$ in
Fig.~\ref{fig:soc}(b). At $\lambda=0$, spin conservation forces the
Josephson coupling to vanish to all orders for both states. Finite
Rashba SOC restores $J_1(\mathbf{r})$, but with qualitatively opposite
behavior at the hexagon center: the response is finite for
$\Delta_{\downarrow\downarrow}$ and vanishes for
$\Delta_{\uparrow\uparrow}$.

This contrast follows directly from the combined spin--spatial
rotation $C_{6z}$ about the hexagon center, under which the orbital
and spin phase factors cancel for $\Delta_{\downarrow\downarrow}$ but
add for $\Delta_{\uparrow\uparrow}$. The $\Delta_{\downarrow\downarrow}$
state decomposes into the $A_1$ and $A_2$ representations of $C_{6v}$,
with the fully symmetric $A_1$ component permitting a finite $J_1$ at
the center. By contrast, the $\Delta_{\uparrow\uparrow}$ state
transforms as the chiral $E_2$ representation; because
$\chi_{C_6}\neq 1$ and $\chi_{C_6}^2\neq 1$, Eq.~\eqref{eq:selection}
enforces $J_1=J_2=0$ at the hexagon center and leaves $J_3$ as the
lowest symmetry-allowed harmonic. Thus, SOC can enable single-pair
tunneling while preserving symmetry-protected spatial zeros.

Although the bright and dark centers in Fig.~\ref{fig:soc} distinguish
the two spin polarizations at fixed orbital chirality, a spatial
$|J_1(\mathbf{r})|$ map with an $s$-wave tip cannot generally
determine the spin state on its own. Because Eq.~\eqref{eq:selection}
constrains only the total spin--orbital representation, singlet and
triplet states belonging to the same irreducible representation can
yield virtually indistinguishable patterns. Indeed, normalizing the
chiral $E_2$ triplet map in Fig.~\ref{fig:soc}(b) and the chiral $E_2$
singlet map in Fig.~\ref{fig:honey}(h) by their respective peaks
leaves a maximum pointwise difference of only $6.6\times 10^{-4}$.
While weak SOC suppresses the triplet peak amplitude relative to the
singlet (by a factor of roughly $64$ at $\lambda=0.01t$), absolute
Josephson magnitudes in phase-diffusive JSTM depend sensitively on
unknown material and junction parameters and therefore cannot reliably distinguish singlet from triplet pairing in practice. Resolving the spin structure in the presence of SOC thus requires combining JSTM symmetry maps with independent spin-sensitive probes, such as NMR Knight-shift measurements, paramagnetic-limit tests, or spin-polarized tunneling, alongside constraints on any coexisting singlet component.

\section{Discussion and Summary}

The symmetry selection rules established above provide a general framework for interpreting atomic-scale Josephson tunneling patterns in unconventional superconductors. Mirror and rotational symmetries constrain the spatial locations of Josephson zeros, while spin symmetry imposes additional restrictions on the allowed harmonics. Experimentally, the spatial distribution of Josephson tunneling can be combined with junction-resistance measurements to identify symmetry-enforced zeros and the leading harmonic contribution. These complementary measurements provide a phase-sensitive approach to constraining competing superconducting pairing states.

Recent JSTM experiments on cuprates and iron-based superconductors demonstrate the experimental relevance of these symmetry constraints. In Pb-substituted Bi-2212 and Bi-2223, the suppression of Josephson tunneling along Cu-plaquette diagonals is consistent with $d_{x^2-y^2}$-wave pairing~\cite{Yao2026,Liang2026}. Similarly, the atomic-scale Josephson patterns observed in monolayer FeSe and Fe(Te,Se) provide evidence for $d$-wave pairing despite fully opened quasiparticle gaps~\cite{Li2026,Wei2026,Mei2026}. Beyond these systems, the same framework offers predictions for other unconventional superconductors. For example, in La$_3$Ni$_2$O$_7$, mirror selection rules can distinguish intralayer $d_{x^2-y^2}$-wave from interlayer $s_{\pm}$-wave pairing through the presence or absence of symmetry-enforced diagonal Josephson zeros~\cite{Qiu3272026,Zhang3272026}. In Sr$_2$RuO$_4$, mirror and rotational selection rules may similarly distinguish competing chiral pairing states through their characteristic nodal lines and isolated zeros~\cite{Pustogow2019,Ghosh2021}.

The framework can also be extended to other unconventional superconductors with different crystal and spin symmetries. In magic-angle twisted bilayer graphene, a chiral $d$-wave state can forbid the first two Josephson harmonics at a threefold rotation center, whereas a fully symmetric $s$-wave state allows the first harmonic~\cite{Oh2021,WuTBG2018}. For candidate spin-triplet superconductors, spatial selection rules
remain relevant when SOC enables first-harmonic Josephson tunneling. In quasi-one-dimensional K$_2$Cr$_3$As$_3$, where low-field Knight-shift measurements indicate $\mathbf{d}\parallel c$~\cite{Yang2021}, a proposed $p_z$-wave state with this spin orientation ($A_1''$)~\cite{WuCr2015} is odd under reflection perpendicular to the chains ($\sigma_h$) and therefore exhibits mirror-enforced $J_1$ zeros on a side face that preserves $\sigma_h$. Similarly, in UTe$_2$, the competing $B_{1u}$ and $B_{3u}$ pairing representations have distinct mirror transformation properties, offering a possible way to distinguish them through atomic-scale Josephson measurements~\cite{LiUTe2025,WangUTe2025}.

Our selection rules also extend directly to spatially modulated pair-density-wave (PDW) states. Although a PDW breaks elementary lattice translations, Eq.~\eqref{eq:selection} remains valid at tip positions invariant under residual point-group operations that transform the modulated order parameter by a global phase $\chi_g$, while fractional translations shifting the gap by a phase $\theta_g$ relate distinct tip positions via $J_n(\mathbf r+\mathbf t)=e^{in\theta_g}J_n(\mathbf r)$. For example, in a unidirectional $8a$-period $s$-wave PDW on the square lattice (Supplemental Material~\cite{SuppMat}), whereas uniform $s$-wave pairing has no symmetry-enforced zeros, odd vertical mirrors at the gap sign-change lines enforce nodal lines in all odd harmonics and half-period translation enforces $J_n(x+4a,y)=(-1)^n J_n(x,y)$.

In summary, we have established a general symmetry-based framework for understanding atomic-scale Josephson tunneling patterns in unconventional superconductors. Crystal symmetries impose selection rules that determine the locations of nodal lines and isolated zeros, while spin-rotation symmetry can forbid entire classes of Josephson harmonics. Spin--orbit coupling modifies these constraints by coupling spin and spatial transformations, but the resulting Josephson response remains governed by the symmetries of the complete junction. Our results establish symmetry selection rules as a general foundation for interpreting atomic-scale Josephson tunneling patterns, providing a phase-sensitive approach to constraining unconventional superconducting order parameters.

\section*{Acknowledgment}
We acknowledge the support by the Ministry of Science and Technology (Grant 2024YFA1408102, 2022YFA1403101), the National Natural Science Foundation of China (12494594, 12621008, 12641401), the Chinese Academy of Sciences Project for Young Scientists in Basic Research (2022YSBR-048), the New Cornerstone Investigator Program, the Shenzhen Natural Science Foundation (JCYJ20240813094203005), Guangdong Provincial Quantum Science Strategic Initiative (GDZX2502001).

\bibliographystyle{apsrev4-2}
\bibliography{references}

\onecolumngrid
\clearpage
\setcounter{section}{0}
\setcounter{equation}{0}
\setcounter{figure}{0}
\setcounter{table}{0}
\renewcommand{\theequation}{S\arabic{equation}}
\renewcommand{\thefigure}{S\arabic{figure}}
\renewcommand{\thetable}{S\arabic{table}}
\renewcommand{\theHsection}{supp.\arabic{section}}
\renewcommand{\theHequation}{supp.\arabic{equation}}
\renewcommand{\theHfigure}{supp.\arabic{figure}}
\renewcommand{\theHtable}{supp.\arabic{table}}

\pdfbookmark[0]{Supplemental Material}{supplement}
\begin{center}
  {\large\bfseries Supplemental Material for\\[3pt]
  Symmetry Selection Rules for Atomic-Scale Josephson Tunneling\\
  in Unconventional Superconductors\par}
\end{center}
\makeatletter
\addtocontents{toc}{\string\tocdepth@restore}
\makeatother
\begingroup
\makeatletter
\def\tocmax@section{2em}
\makeatother
\tableofcontents
\endgroup

\section{Lattice Hamiltonians and pair potentials}
\label{sec:model}

\subsection{General setup}
We measure energy in units of the nearest-neighbor hopping $t$ and
length in units of the nearest-neighbor spacing $a$. In a site-major
basis with spin grouped within each site, the Bogoliubov--de Gennes
Hamiltonian is
\begin{equation}
 H_{\mathrm{BdG}}(\bm{k})=
 \begin{pmatrix}h(\bm{k})&\Delta(\bm{k})\\
                 \Delta^\dagger(\bm{k})&-h^T(-\bm{k})\end{pmatrix},
 \qquad
 \Delta(\bm{k})=\Psi(\bm{k})\otimes\mathrm{i}\sigma_y+
           \sum_{j=x,y,z}D_j(\bm{k})\otimes\sigma_j\mathrm{i}\sigma_y ,
 \label{eq:gap}
\end{equation}
where $\sigma_j$ are spin Pauli matrices. For a static pair potential,
Fermi statistics enforce $\Delta(\bm{k})=-\Delta^T(-\bm{k})$, so
$\Psi(\bm{k})=\Psi^T(-\bm{k})$ and $D_j(\bm{k})=-D_j^T(-\bm{k})$.
Every pair potential is normalized to the same overall scale $\Delta_0$
via
$\langle\operatorname{Tr}(\Delta^\dagger\Delta)/(2n_s)\rangle_{\mathrm{BZ}}=\Delta_0^2$,
where $n_s$ is the number of sites per unit cell and
$\langle\cdots\rangle_{\mathrm{BZ}}$ denotes the Brillouin-zone
average.

\subsection{Square lattice}
The one-site square lattice has normal-state Hamiltonian
$h(\bm{k})=[-2t(\cos k_x a+\cos k_y a)-\mu]\sigma_0$, where $\mu$ is
the chemical potential and $\sigma_0$ is the spin identity.
Table~\ref{tab:square-singlets} lists the singlets in Fig.~\ref{fig:square} and two
nearest-neighbor $p$-wave triplets. The singlets have $D_x=D_y=D_z=0$.
For the $S_z=0$ triplets, only $D_z$ is nonzero. The orbital doublet $E$
and the axial spin component $A_2$ give the total irrep $E\otimes A_2=E$.
All Josephson harmonics vanish for these triplets in the single-mode
contact model (Sec.~\ref{sec:contact}).
\begin{table}[ht]
\caption{Square-lattice pair potentials at zero SOC.}
\label{tab:square-singlets}
\centering
\begin{tabular}{@{}lllll@{}}
\toprule
Panel & Total $C_{4v}$ irrep & Spin & Orbital form & Pair potential\\
\midrule
1(a) & $A_1$ & singlet & $s$ & $\Psi/\Delta_0=1$\\
1(b) & $A_2$ & singlet & $g$ &
  $\Psi/\Delta_0=\sqrt{8}\,(\cos k_x a-\cos k_y a)\sin k_x a\sin k_y a$\\
1(c) & $B_1$ & singlet & $d_{x^2-y^2}$ & $\Psi/\Delta_0=\cos k_x a-\cos k_y a$\\
1(d) & $B_2$ & singlet & $d_{xy}$ & $\Psi/\Delta_0=-2\sin k_x a\sin k_y a$\\
\addlinespace
--- & $E$ & triplet & $p_x$ & $D_z/\Delta_0=\sqrt{2}\sin k_x a$\\
--- & $E$ & triplet & $p_x+\mathrm{i}p_y$ & $D_z/\Delta_0=\sin k_x a+\mathrm{i}\sin k_y a$\\
\bottomrule
\end{tabular}
\end{table}

\subsection{Honeycomb lattice}

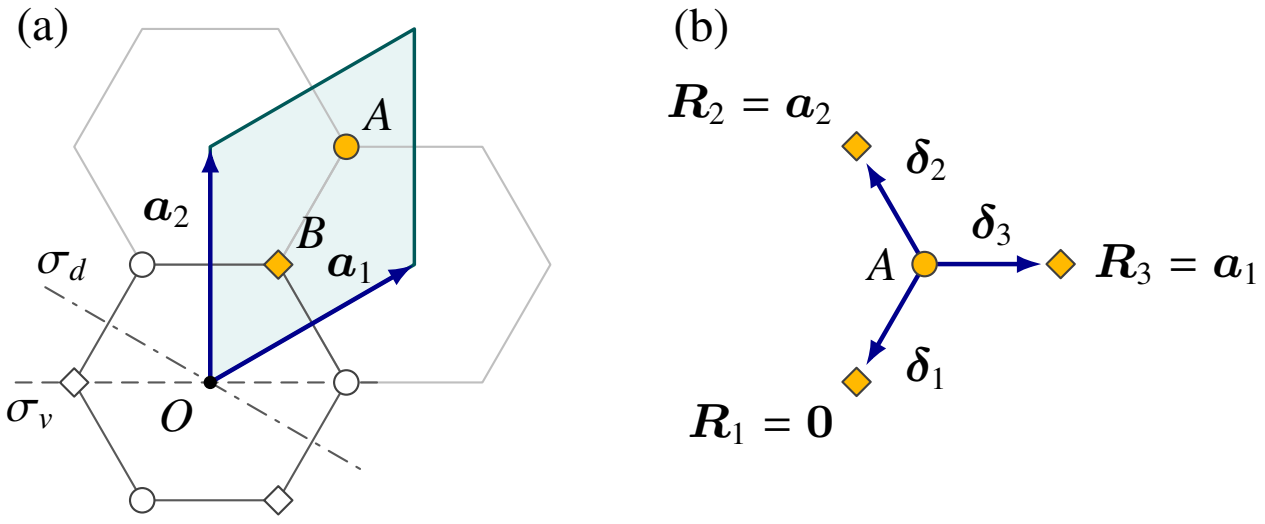
\begin{figure}[htbp]
 \centering
 \begin{tikzpicture}[
   x=9mm,y=9mm,font=\small,line cap=round,line join=round,
   site A/.style={circle,draw=black!75,fill=orange!55!yellow,
                 inner sep=0pt,minimum size=4.6pt},
   site B/.style={diamond,draw=black!75,fill=orange!55!yellow,
                 inner sep=0pt,minimum size=5.5pt},
   vector/.style={draw=blue!55!black,line width=.85pt,
                  -{Latex[length=1.7mm,width=1.2mm]}}
 ]
  \coordinate (hc-origin) at (0,0);
  \coordinate (hc-a1) at (1.5,{sqrt(3)/2});
  \coordinate (hc-a2) at (0,{sqrt(3)});
  \coordinate (hc-a12) at (1.5,{3*sqrt(3)/2});
  \coordinate (hc-site-a) at (1,{sqrt(3)});
  \coordinate (hc-site-b) at (60:1);
  \fill[teal!9] (hc-origin)--(hc-a1)--(hc-a12)--(hc-a2)--cycle;
  \foreach \center in {hc-a1,hc-a2} {
   \begin{scope}[shift={(\center)}]
    \draw[black!25] (0:1)--(60:1)--(120:1)--(180:1)--(240:1)--(300:1)--cycle;
   \end{scope}
  }
  \draw[black!65] (0:1)--(60:1)--(120:1)--(180:1)--(240:1)--(300:1)--cycle;
  \draw[teal!70!black,line width=.65pt]
       (hc-origin)--(hc-a1)--(hc-a12)--(hc-a2)--cycle;
  \draw[black!65,densely dashed] (-1.43,0)--(1.28,0);
  \draw[black!65,dash pattern=on 4pt off 2pt on .8pt off 2pt]
       (150:1.4)--(330:1.3);
  \node[below] at (-1.32,0) {$\sigma_v$};
  \node[above] at (150:1.25) {$\sigma_d$};
  \draw[vector] (hc-origin)--node[pos=.69,above] {$\bm{a}_1$} (hc-a1);
  \draw[vector] (hc-origin)--node[pos=.72,left] {$\bm{a}_2$} (hc-a2);
  \foreach \angle in {0,120,240} {\node[site A,fill=white] at (\angle:1) {};}
  \foreach \angle in {180,300} {\node[site B,fill=white] at (\angle:1) {};}
  \node[site A] at (hc-site-a) {};
  \node[site B] at (hc-site-b) {};
  \fill (hc-origin) circle[radius=1.25pt];
  \node[below left] at (hc-origin) {$O$};
  \node[above right] at (hc-site-a) {$A$};
  \node[above right] at (hc-site-b) {$B$};
  \node[anchor=west] at (-1.55,2.6) {(a)};

  \node[anchor=west] at (3.28,2.6) {(b)};
  \begin{scope}[shift={(5.25,.87)}]
   \draw[vector,shorten <=2.5pt,shorten >=3.4pt]
        (0,0)--node[pos=.56,below right] {$\bm{\delta}_1$} (240:1);
   \draw[vector,shorten <=2.5pt,shorten >=3.4pt]
        (0,0)--node[pos=.56,above right] {$\bm{\delta}_2$} (120:1);
   \draw[vector,shorten <=2.5pt,shorten >=3.4pt]
        (0,0)--node[midway,above] {$\bm{\delta}_3$} (0:1);
   \node[site A] at (0,0) {};
   \foreach \angle in {0,120,240} {\node[site B] at (\angle:1) {};}
   \node[left=2pt] at (0,0) {$A$};
   \node[below left=1pt] at (240:1) {$\bm{R}_1=\bm{0}$};
   \node[above left=1pt] at (120:1) {$\bm{R}_2=\bm{a}_2$};
   \node[right=3pt] at (0:1) {$\bm{R}_3=\bm{a}_1$};
  \end{scope}
 \end{tikzpicture}
 \caption{Honeycomb lattice geometry. (a) The shaded primitive cell has
 edges $\bm{a}_1,\bm{a}_2$ from the hexagon center $O$. The gold circle
 and diamond mark the $A$ and $B$ sites of this cell. Dashed lines show
 representative mirrors $\sigma_v$ and $\sigma_d$. (b) The three bond
 vectors $\bm{\delta}_\nu$ from $A$ to its nearest $B$ neighbors and
 the corresponding cell shifts $\bm{R}_\nu$.}
 \label{fig:hc-geometry}
\end{figure}

\paragraph{Geometry and normal-state Hamiltonian.}
Figure~\ref{fig:hc-geometry}(a) shows the primitive cell spanned by
$\bm{a}_1=(3/2,\sqrt{3}/2)a$ and $\bm{a}_2=(0,\sqrt{3})a$ from the
hexagon center $O$. The basis sites are $\bm{r}_A=(1,\sqrt{3})a$ and
$\bm{r}_B=(1/2,\sqrt{3}/2)a$. The $\sigma_v$ mirrors pass through
opposite vertices, while the $\sigma_d$ mirrors pass through opposite
bond midpoints. From an $A$ site, the three
nearest-neighbor $AB$ bond vectors $\bm{\delta}_\nu=\bm{r}_B+\bm{R}_\nu-\bm{r}_A$
and their relative cell shifts $\bm{R}_\nu$ are shown in
Fig.~\ref{fig:hc-geometry}(b) and given by
\begin{align}
 \bm{\delta}_1&=a\bigl(-\tfrac{1}{2},-\tfrac{\sqrt{3}}{2}\bigr), & \bm{R}_1&=\bm{0},\nonumber\\
 \bm{\delta}_2&=a\bigl(-\tfrac{1}{2},\,\tfrac{\sqrt{3}}{2}\bigr), & \bm{R}_2&=\bm{a}_2,\nonumber\\
 \bm{\delta}_3&=a(1,0), & \bm{R}_3&=\bm{a}_1.
 \label{eq:hc-bonds}
\end{align}

Using the cell-periodic Fourier convention, we define the three
nearest-neighbor phase factors $\eta_\nu(\bm{k})=e^{\mathrm{i}\bm{k}\cdot\bm{R}_\nu}$
and their sum $\gamma(\bm{k})=\sum_{\nu=1}^3 \eta_\nu(\bm{k})$. The
normal-state Hamiltonian has diagonal blocks
$h_{AA}=h_{BB}=-\mu\sigma_0$, off-diagonal block $h_{BA}=h_{AB}^\dagger$,
and
\begin{equation}
 h_{AB}(\bm{k})=\sum_{\nu=1}^3 \eta_\nu(\bm{k})
 \left[-t\sigma_0+\mathrm{i}\lambda\,(\hat{\bm{\delta}}_\nu\times\bm{\sigma})_z\right],
 \label{eq:rashba}
\end{equation}
where $\hat{\bm{\delta}}_\nu=\bm{\delta}_\nu/a$ and $\lambda$ is the
Rashba spin--orbit coupling ($\lambda=0$ in Figs.~\ref{fig:honey} and \ref{fig:triplets};
$\lambda=0.01t$ in Fig.~\ref{fig:soc}).

\paragraph{Pairing building blocks.}
We construct all honeycomb pair potentials in Figs.~\ref{fig:honey}--\ref{fig:soc} from two
families of orbital form factors, combined with the diagonal sublattice
matrices $\tau_0$ (equal sign on $A$ and $B$, symmetry $A_1$) and
$\tau_z$ (opposite signs on $A$ and $B$, symmetry $B_1$, since $C_{6z}$
and $\sigma_d$ exchange $A$ and $B$ while $\sigma_v$ preserves them):

\begin{enumerate}
\item \textit{Same-sublattice harmonics.} The three second-neighbor
bond directions $\bm{a}_1$, $\bm{a}_2$, and $\bm{a}_2-\bm{a}_1$ give
the even $E_2$ doublet $(c_1,c_2)$. We use its cubic combination to
construct the $i$-wave harmonic $I_{\mathrm{hc}}$.
\begin{align}
 c_1(\bm{k})&=\frac{\cos(\bm{k}\cdot\bm{a}_1)+\cos[\bm{k}\cdot(\bm{a}_2-\bm{a}_1)]
                   -2\cos(\bm{k}\cdot\bm{a}_2)}{\sqrt{3}},\nonumber\\
 c_2(\bm{k})&=-\cos(\bm{k}\cdot\bm{a}_1)+\cos[\bm{k}\cdot(\bm{a}_2-\bm{a}_1)],\nonumber\\
 I_{\mathrm{hc}}(\bm{k})&=-\frac{1}{\sqrt{3}}\operatorname{Im}\!\left[(c_1+\mathrm{i}c_2)^3\right]
                         =-\frac{c_2}{\sqrt{3}}\left(3c_1^2-c_2^2\right).
 \label{eq:like}
\end{align}
Evaluating $c_1+\mathrm{i}c_2$ at $C_{6z}^{-1}\bm{k}$ multiplies it by
$e^{2\pi\mathrm{i}/3}$. Reflection in the vertex mirror along $x$
sends it to its complex conjugate. The cube is invariant under $C_{6z}$.
Composing the vertex mirror with rotations generates both mirror
families, so each mirror sends the cube to its complex conjugate.
The imaginary part is therefore odd under both mirror families, giving
$A_2$ symmetry throughout the Brillouin zone. Near $\Gamma$,
$c_1\propto -(k_x^2-k_y^2)$ and $c_2\propto 2k_x k_y$,
giving $I_{\mathrm{hc}}\propto |\bm{k}|^6\sin(6\theta_{\bm{k}})$,
where $\theta_{\bm{k}}$ is the polar angle of $\bm{k}$. The real-space
form of $I_{\mathrm{hc}}$ has support on same-sublattice bonds of length
$\sqrt{21}\,a$.

\item \textit{Nearest-neighbor $AB$ bond harmonics.} The two normalized
$AB$ bond combinations orthogonal to $\gamma(\bm{k})$ under the
Brillouin-zone inner product are
\begin{equation}
 u_1(\bm{k})=\frac{\eta_1(\bm{k})+\eta_2(\bm{k})-2\eta_3(\bm{k})}{\sqrt{6}},
 \qquad
 u_2(\bm{k})=\frac{\eta_1(\bm{k})-\eta_2(\bm{k})}{\sqrt{2}}.
 \label{eq:unlike}
\end{equation}
For any $AB$ form factor $u(\bm{k})$, Fermi antisymmetry
$\Delta(\bm{k})=-\Delta^T(-\bm{k})$ fixes the $BA$ block of the
singlet and triplet sublattice matrices to
\begin{equation}
 \mathcal{S}[u]=\begin{pmatrix}0&u(\bm{k})\\u(-\bm{k})&0\end{pmatrix},
 \qquad
 \mathcal{T}[u]=\begin{pmatrix}0&-\mathrm{i}u(\bm{k})\\\mathrm{i}u(-\bm{k})&0\end{pmatrix},
 \label{eq:matrices}
\end{equation}
where $u(-\bm{k})$ negates $\bm{k}$ without conjugating the complex
coefficients of a chiral combination (and the overall $-\mathrm{i}$ in
$\mathcal{T}$ is a basis phase). Because $\mathcal{S}$ and
$\mathcal{T}$ assign equal and opposite signs to reversed bonds,
$(u_1,u_2)$ generate the orbital $E_2$ doublet $(d_{x^2-y^2},d_{xy})$
inside $\mathcal{S}$ and the orbital $E_1$ doublet $(p_x,p_y)$ inside
$\mathcal{T}$.
\end{enumerate}

\paragraph{Catalog of honeycomb states.}
Table~\ref{tab:honeycomb-states} summarizes all honeycomb pair potentials in Figs.~\ref{fig:honey}--\ref{fig:soc}
and their total $C_{6v}$ representations under joint lattice and spin
operations.

\begin{table}[ht]
\caption[Honeycomb-lattice pair potentials and total C6v representations]{Honeycomb-lattice pair potentials and total $C_{6v}$ representations.}
\label{tab:honeycomb-states}
\centering
\begin{tabular}{@{}lllll@{}}
\toprule
Panel & Total $C_{6v}$ irrep(s) & Spin & Orbital form & Pair potential\\
\midrule
2(a) & $A_1$ & singlet & $s$ & $\Psi/\Delta_0=\tau_0$\\
2(b) & $A_2$ & singlet & $i$ & $\Psi/\Delta_0=I_{\mathrm{hc}}\tau_0$\\
2(c) & $B_1$ & singlet & $s$ & $\Psi/\Delta_0=\tau_z$\\
2(d) & $B_2$ & singlet & $i$ & $\Psi/\Delta_0=I_{\mathrm{hc}}\tau_z$\\
2(e) & $E_1$ & singlet & $d$ & $\Psi/\Delta_0=c_1\tau_z$\\
2(f) & $E_1$ & singlet & $d+\mathrm{i}d$ & $\Psi/\Delta_0=(c_1+\mathrm{i}c_2)\tau_z/\sqrt{2}$\\
2(g) & $E_2$ & singlet & $d$ & $\Psi/\Delta_0=\mathcal{S}[u_1]$\\
2(h) & $E_2$ & singlet & $d+\mathrm{i}d$ & $\Psi/\Delta_0=\mathcal{S}[(u_1-\mathrm{i}u_2)/\sqrt{2}]$\\
\addlinespace
3(a) & $E_1$ & triplet & $p_x$ & $D_z/\Delta_0=\mathcal{T}[u_1]$\\
3(b) & $E_1$ & triplet & $p_x+\mathrm{i}p_y$ & $D_z/\Delta_0=\mathcal{T}[(u_1+\mathrm{i}u_2)/\sqrt{2}]$\\
\addlinespace
4(a) & $A_1$ and $A_2$ & triplet & $p_x+\mathrm{i}p_y$ & $\downarrow\downarrow$, Eq.~\eqref{eq:polarized-gaps}\\
4(b) & $E_2$ & triplet & $p_x+\mathrm{i}p_y$ & $\uparrow\uparrow$, Eq.~\eqref{eq:polarized-gaps}\\
\bottomrule
\end{tabular}
\end{table}

For every singlet state, the spin factor $\mathrm{i}\sigma_y$ is
invariant under spin rotations, so the total irrep equals the orbital
irrep (multiplying by $\tau_z$ shifts $A_1\leftrightarrow B_1$,
$A_2\leftrightarrow B_2$, and $E_2\otimes B_1=E_1$). For the $S_z=0$
triplets in Fig.~\ref{fig:triplets}, combining the orbital $E_1$ doublet with the axial
spin component $D_z$ ($A_2$) gives $E_1\otimes A_2=E_1$. Because the
zero-SOC sample, contact, and singlet tip are invariant under any
global spin rotation $U$ [$U(\mathrm{i}\sigma_y)U^T=\mathrm{i}\sigma_y$],
rotating the $\bm{d}$-vector from $\hat{\bm{z}}$ to any other spin axis
leaves the free energy and all harmonics unchanged. The irrep
decomposition of the polarized states in Fig.~\ref{fig:soc} is derived in
Sec.~\ref{sec:soc}.

\clearpage
\section{Contact projection and Josephson harmonics}
\label{sec:contact}

\subsection{Tunneling contact and perturbative harmonics}
Let $c_{is}$ annihilate an electron in the sample Wannier orbital $w_i$
centered at $\bm{r}_i$, and let $a_s$ annihilate an electron in the
single tip mode. The tunneling Hamiltonian is
$H_T=\sum_{i,s}W_i(\bm{r})c^\dagger_{is}a_s+\mathrm{H.c.}$, where
$\bm{r}$ is the lateral projection of the tip position onto the sample
plane and $W_i(\bm{r})$ is a real, spin-independent tunneling
amplitude. Modeling the Wannier vacuum tail by a normalized 3D
hydrogenic $1s$-like envelope with decay length $\ell$, we evaluate
$W_i(\bm{r})$ at tip height $h_{\mathrm{tip}}$ and lateral distance
$\rho_i=|\bm{r}-\bm{r}_i|$ with a smooth radial cutoff
$\mathcal{C}(\rho_i)$:
\begin{equation}
 W_i(\bm{r})=\frac{W_0}{\sqrt{\pi(\ell/a)^3}}
 \exp\!\left(-\frac{\sqrt{\rho_i^2+h_{\mathrm{tip}}^2}}{\ell}\right)
 \mathcal{C}(\rho_i).
 \label{eq:tip-hopping}
\end{equation}
The radial window satisfies $\mathcal{C}(\rho_i)=1$ for
$\rho_i\leq 7a$, $\mathcal{C}(\rho_i)=0$ for $\rho_i\geq 8a$, and
$\mathcal{C}(\rho_i)=q^3(10-15q+6q^2)$ with $q=(8a-\rho_i)/a$ in
between, joining $W_i(\bm{r})$ and its first two derivatives
continuously at both boundaries.

We take the tip gap real and positive and write the sample gap as
$e^{\mathrm{i}\phi}\Delta(\bm{k})$, where
$\phi=\phi_{\mathrm{sample}}-\phi_{\mathrm{tip}}$. We evaluate $F_{ij}$
and $F_c$ using $\Delta(\bm{k})$ in Eq.~\eqref{eq:gap}.
At fermionic Matsubara frequencies
$\omega_m=(2m+1)\pi {k_B} T$ ($m\in\mathbb{Z}$), we obtain
$F_{ij}(\mathrm{i}\omega_m)$ by inverse Fourier transforming the
electron--hole block of $(\mathrm{i}\omega_m-H_{\mathrm{BdG}}(\bm{k}))^{-1}$.
In the cell-periodic convention the Fourier factor is
$e^{\mathrm{i}\bm{k}\cdot(\bm{R}_i-\bm{R}_j)}$, where $\bm{R}_i$
is the Bravais vector of the unit cell containing site $i$. The
contraction with $W_i(\bm{r})W_j(\bm{r})$ gives $F_c$ in Eq.~\eqref{eq:contact} of
the main text. The same contraction of the sample electron--electron
block gives the normal self-energy $G_c$.

For a conventional $s$-wave tip with gap magnitude $\Delta_t$ and
a flat normal density of states per spin of $1/(2B)$ on $[-B,B]$,
the electron--hole and hole--electron blocks of the isolated tip
Green function are $-f_t\mathrm{i}\sigma_y$ and
$+f_t\mathrm{i}\sigma_y$, respectively, with
\begin{equation}
 f_t(\omega_m)=\int_{-B}^{B}\frac{\mathrm{d}\xi}{2B}\,
       \frac{\Delta_t}{\omega_m^2+\xi^2+\Delta_t^2}.
 \label{eq:tip-prop}
\end{equation}
The phase-dependent free energy in Eq.~\eqref{eq:omega-main} of the main text is
$\Omega_J=\Omega-\Omega_0$, where $\Omega_0$ is the phase-independent
part of the junction free energy. Integrating out the sample gives
the contact correction
$-({k_B} T/2)\sum_m\operatorname{Tr}\ln(1-\mathcal{G}_t\Sigma_t)$, where
$\mathcal{G}_t$ is the isolated tip Green function and $\Sigma_t$
is the sample self-energy. The trace runs over spin and Nambu indices.
The hole hopping is $-W_i$, so the electron--hole block of $\Sigma_t$ is
$-e^{\mathrm{i}\phi}F_c$. The coefficient of $e^{\mathrm{i}\phi}$ in
$\mathcal{G}_t\Sigma_t$ is block triangular with a single nonzero
diagonal block $-f_t\mathrm{i}\sigma_y F_c$. Since $\Sigma_t$ is
second order in tunneling, the linear and quadratic terms of the
logarithm give the leading first and second harmonics.
After the Matsubara sum the coefficients of $e^{\pm\mathrm{i}n\phi}$
are conjugates. Combining them into
$-\operatorname{Re}(J_n e^{\mathrm{i}n\phi})$ cancels the Nambu factor
of $1/2$. The second harmonic retains the factor of $1/2$ from the
quadratic term.
\begin{align}
 J_1(\bm{r})&={k_B} T\sum_m f_t(\omega_m)
   \operatorname{Tr}_{\mathrm{spin}}\!\left[F_c(\bm{r},\mathrm{i}\omega_m)\mathrm{i}\sigma_y\right]+O(W^4),
 \label{eq:j1}\\
 J_2(\bm{r})&=-\frac{{k_B} T}{2}\sum_m f_t(\omega_m)^2
   \operatorname{Tr}_{\mathrm{spin}}\!\left[\left(F_c(\bm{r},\mathrm{i}\omega_m)\mathrm{i}\sigma_y\right)^2\right]+O(W^6).
 \label{eq:j2}
\end{align}

\paragraph{Numerical parameters.}
All calculations use contact parameters $W_0=0.1t$, $h_{\mathrm{tip}}=a$,
and $\ell=0.5a$, and electronic parameters $\mu=-2t$, $\Delta_0=0.05t$,
$\Delta_t=0.005t$, $B=t$, and ${k_B} T=0.001t$, on a $1024\times 1024$
momentum mesh and a $201\times 201$ Cartesian tip grid. The $|J_1|$
maps in Figs.~\ref{fig:square}, \ref{fig:honey}, and \ref{fig:soc} evaluate the $O(W^2)$ term of
Eq.~\eqref{eq:j1}, while the $|J_2|$ maps in Figs.~\ref{fig:triplets}
and~\ref{fig:f-triplet} evaluate the $O(W^4)$ term of Eq.~\eqref{eq:j2}.

\subsection{Triplet projection and odd-frequency pairing}
At zero SOC, spin conservation imposes an immediate selection rule: a
singlet tip supplies zero net $S_z$, whereas transferring $n$ pairs
into a fully spin-polarized condensate requires spin angular momentum
$\pm n\hbar$ ($\uparrow\uparrow$ or $\downarrow\downarrow$), enforcing
$J_n(\bm{r})=0$ for all $n$ and $\bm{r}$. By contrast, spin
conservation permits two-pair transfer into any triplet condensate that
is not fully spin-polarized (such as an $S_z=0$ state).

With a single spatial tip mode, only the part of the triplet propagator
that changes sign under $\omega_m\to-\omega_m$ can contribute to $F_c$.
Fermi statistics give $F_{ji}(\mathrm{i}\omega_m)=-F_{ij}^{T}(-\mathrm{i}\omega_m)$,
with the transpose acting on spin. For the zero-SOC $S_z=0$ triplets in
Fig.~\ref{fig:triplets} and Sec.~\ref{sec:f-triplets}, $F_{ij}$ is spin symmetric,
so $F_{ij}^{T}=F_{ij}$. Because the weight $W_iW_j$ is symmetric
under $i\leftrightarrow j$, symmetrizing Eq.~\eqref{eq:contact} of the main text gives
\begin{equation}
 F_c(\bm{r},\mathrm{i}\omega_m)=\frac{1}{2}\sum_{ij} W_iW_j
 \bigl[F_{ij}(\mathrm{i}\omega_m)-F_{ij}(-\mathrm{i}\omega_m)\bigr].
 \label{eq:triplet-projection}
\end{equation}
If $F_c$ vanishes at all frequencies, both anomalous blocks of the tip
self-energy vanish, leaving a $\phi$-independent normal self-energy and
eliminating all Josephson harmonics for fixed electrode gaps.

To see when a triplet can give a nonzero $F_c$ in
Eq.~\eqref{eq:triplet-projection}, write the odd-frequency part of the BdG Green function as \(-\mathrm{i}\omega_m(\omega_m^2+H_{\mathrm{BdG}}^2)^{-1}\), where the off-diagonal electron–hole block of \(H_{\mathrm{BdG}}^2\) is \(h(\bm{k})\Delta(\bm{k})-\Delta(\bm{k})h^T(-\bm{k})\):
\begin{itemize}
\item \textit{Cancellation on the one-orbital square lattice.} Whenever
$h(\bm{k})\Delta(\bm{k})=\Delta(\bm{k})h^T(-\bm{k})$,
$H_{\mathrm{BdG}}^2$ is block diagonal in electron--hole space. The
anomalous propagator is then strictly even in frequency, so
Eq.~\eqref{eq:triplet-projection} gives $F_c=0$ everywhere. This holds
for the clean single-orbital square lattice with an even dispersion.
\item \textit{Generation on the honeycomb lattice.} At $\lambda=0$,
real nearest-neighbor hopping gives $h^T(-\bm{k})=h(\bm{k})$, reducing
the off-diagonal block of $H_{\mathrm{BdG}}^2$ to the sublattice
commutator $[h(\bm{k}),\Delta(\bm{k})]$. For both $p$-wave triplets in
Fig.~\ref{fig:triplets}, inter-sublattice hopping generates a leading large-frequency
odd-frequency term proportional to $[h,D_z]/(\mathrm{i}\omega_m)^3$.
Both commutators are proportional to $\tau_z$ (opposite signs on $A$
and $B$), leaving $F_c$ finite when the tip weights the two
sublattices unequally.
\end{itemize}

Writing the resulting projected triplet matrix as
$F_c=(\bm{f}_c\cdot\bm{\sigma})\mathrm{i}\sigma_y$, the spin trace in
Eq.~\eqref{eq:j1} vanishes identically, while the spin trace in
Eq.~\eqref{eq:j2} yields
\begin{equation}
 \operatorname{Tr}_{\mathrm{spin}}\!\left[(F_c\mathrm{i}\sigma_y)^2\right]
 = 2\,\bm{f}_c\cdot\bm{f}_c
 = 2\!\left(f_{c,z}^{\,2}-F_{c,\uparrow\uparrow}F_{c,\downarrow\downarrow}\right).
 \label{eq:triplet-trace}
\end{equation}
Two-pair transfer thus proceeds either through two $S_z=0$ pairs or
through one $\uparrow\uparrow$ and one $\downarrow\downarrow$ pair.
Though $\bm{f}_c(\mathrm{i}\omega_m)$ is odd in frequency, its
bilinear square is even and can survive the Matsubara sum in Eq.~\eqref{eq:j2}.

\subsection{Symmetry-enforced zeros of the contact projection}
Consider a normal-state junction symmetry $g$ that fixes a tip position
$\bm{r}_0$, leaving the spatial tip mode invariant while rotating spin
by a unitary matrix $U_g$. If the sample gap is an eigenstate of $g$
with eigenvalue $\chi_g$, its anomalous Green function acquires that
same phase. Projection onto the single tip mode then gives
\begin{equation}
 U_g F_c(\bm{r}_0,\mathrm{i}\omega_m) U_g^T
   = \chi_g F_c(\bm{r}_0,\mathrm{i}\omega_m).
 \label{eq:contact-symmetry}
\end{equation}
This distinguishes two origins for the zeros of $|J_2(\bm{r})|$ in
Fig.~\ref{fig:triplets} at zero SOC:
\begin{itemize}
\item \textit{Single-mode projection zeros ($\chi_g=-1$).} At zero SOC,
purely spatial operations act with $U_g=\sigma_0$. Both the vertical
$\sigma_d$ mirror for the real $p_x$ state [Fig.~\ref{fig:triplets}(a)] and
bond-centered $C_{2z}$ for both states [Figs.~\ref{fig:triplets}(a) and~3(b)] reverse
the gap ($\chi_g=-1$). Although Eq.~\eqref{eq:selection} of the main text permits even
harmonics when $\chi_g=-1$, Eq.~\eqref{eq:contact-symmetry} forces
$F_c=0$ at all frequencies, eliminating every harmonic within the
single-mode model.
\item \textit{Contact-independent rotation zeros ($\chi_g^2\neq 1$).}
For the chiral state [Fig.~\ref{fig:triplets}(b)], $C_{6z}$ at hexagon centers and
$C_{3z}$ at atomic sites satisfy $\chi_g^2\neq 1$, so Eq.~\eqref{eq:selection} of the
main text forbids $J_2$ for any contact preserving those rotations.
\end{itemize}

\subsection{Phase-diffusive conductance and resistance scaling}
In weak incoherent pair tunneling, harmonic $n$ transfers charge
$q_n=2ne$ with tunneling amplitude $|J_n|/2$, while the electromagnetic
environment absorbs energy $E$ with probability density $P_n(E)$. At
bias voltage $V$, the forward and reverse transition rates are
$(2\pi/\hbar)(|J_n|/2)^2 P_n(\pm q_n V)$~\cite{Senkpiel2020}. Using
detailed balance, $P_n(-E)=e^{-E/({k_B} T)}P_n(E)$, the zero-bias linear
conductance from pair transfer is
\begin{equation}
 g(0)=\frac{\pi}{2\hbar {k_B} T}\sum_{n\ge 1} q_n^2 P_n(0)|J_n|^2
 \label{eq:phase-diffusion}
\end{equation}
to leading order in the Josephson couplings, with distinct harmonics
adding incoherently.

To test the harmonic order experimentally, one sweeps the normal-state
junction resistance $R_J$ at generic tip positions and extracts $g(0)$
after subtracting the quasiparticle background. Provided all $W_i$
rescale uniformly ($R_J^{-1}\propto W^2$) and $P_n(0)$ remains
effectively fixed over the sweep, a dominant $O(W^2)$ first harmonic
gives $g(0)\propto R_J^{-2}$, whereas a leading $O(W^4)$ second
harmonic (when spin conservation forbids $J_1$ across the entire scan)
gives $g(0)\propto R_J^{-4}$.

\clearpage
\section{Spin polarization and rotation symmetry with Rashba coupling}
\label{sec:soc}

\subsection{Polarized states and combined symmetry representations}
The two fully spin-polarized states in Fig.~\ref{fig:soc} use the same
nearest-neighbor orbital matrix as Fig.~\ref{fig:triplets}(b), but occupy only a single
equal-spin block:
\begin{equation}
 \Delta_{\downarrow\downarrow}^{\mathrm{(a)}}(\bm{k})
 = \Delta_{\uparrow\uparrow}^{\mathrm{(b)}}(\bm{k})
 = \sqrt{2}\,\Delta_0\,\mathcal{T}\bigl[(u_1+\mathrm{i}u_2)/\sqrt{2}\bigr].
 \label{eq:polarized-gaps}
\end{equation}
Relative to the $S_z=0$ state of Fig.~\ref{fig:triplets}(b) (which populates two equal
off-diagonal spin blocks), the prefactor $\sqrt{2}$ preserves the
overall normalization of Sec.~\ref{sec:model}, while $\mathcal{T}$
supplies the orbital antisymmetry required for equal-spin triplet
pairing.

Under a sixfold rotation $C_{6z}$ about a hexagon center
($\theta=\pi/3$), the orbital matrix in Eq.~\eqref{eq:polarized-gaps}
acquires a phase $e^{-\mathrm{i}\theta}$, while each spin transforms by
$\exp(-\mathrm{i}\theta\sigma_z/2)$. This contributes spin factors
$e^{+\mathrm{i}\theta}$ for $\downarrow\downarrow$ and
$e^{-\mathrm{i}\theta}$ for $\uparrow\uparrow$, leading to distinct
total $C_{6v}$ representations:
\begin{itemize}
\item \textit{State in Fig.~\ref{fig:soc}(a) ($\downarrow\downarrow$, $A_1\oplus A_2$).}
The orbital and spin phases cancel under $C_{6z}$, giving total
rotation eigenvalue $1$. A vertical mirror reverses both orbital
chirality and axial spin, exchanging
$(p_x+\mathrm{i}p_y)\downarrow\downarrow$ with
$(p_x-\mathrm{i}p_y)\uparrow\uparrow$. The state therefore decomposes
into mirror-even ($A_1$) and mirror-odd ($A_2$) components, with the
$A_1$ component permitting a finite $J_1$ at the hexagon center.
\item \textit{State in Fig.~\ref{fig:soc}(b) ($\uparrow\uparrow$, chiral $E_2$).}
The orbital and spin phases add under $C_{6z}$, yielding total rotation
eigenvalue $\chi_{C_{6z}}=e^{-2\mathrm{i}\theta}$, which identifies
the chiral $E_2$ representation.
\end{itemize}

\subsection{Selection rules at high-symmetry positions}
Away from fixed points, $C_{6z}$ about a hexagon center maps distinct
tip positions into one another while changing either gap only by an
overall phase, so both $|J_1(\bm{r})|$ maps in Fig.~\ref{fig:soc} are sixfold
symmetric. At the high-symmetry fixed points of Fig.~\ref{fig:soc}(b), the general
selection rule [Eq.~\eqref{eq:selection} of the main text] allows harmonics with $n$ a
multiple of $3$, whereas the single-mode contact imposes a stricter
suppression:
\begin{itemize}
\item \textit{Hexagon center ($C_{6z}$, $\theta=\pi/3$).} In
Eq.~\eqref{eq:contact-symmetry}, the spin components of
$U_{C_{6z}}F_c U_{C_{6z}}^T$ transform with eigenvalues $1$ and
$e^{\pm\mathrm{i}\theta}$. None matches the gap eigenvalue
$e^{-2\mathrm{i}\theta}$ at $\theta=\pi/3$, forcing $F_c=0$ at all
frequencies; every harmonic---including $J_3$---therefore vanishes at
the hexagon center in the single-mode model.
\item \textit{Atomic sites ($C_{3z}$, $\theta=2\pi/3$).} Unlike at the
hexagon center, $C_{3z}$ does not force $F_c=0$, yet all harmonics
still vanish in the single-mode model. A site-centered $C_{3z}$ equals
the hexagon-centered $C_{6z}^2$ followed by a Bravais translation,
leaving the uniform gap of Fig.~\ref{fig:soc}(b) with eigenvalue
$\chi_{C_{3z}}=e^{-2\mathrm{i}\theta}=e^{+\mathrm{i}\theta}$ (since
$3\theta=2\pi$). In Eq.~\eqref{eq:contact-symmetry},
$U_{C_{3z}}=\exp(-\mathrm{i}\theta\sigma_z/2)$ multiplies the
$\uparrow\uparrow$, opposite-spin, and $\downarrow\downarrow$ entries
of $F_c$ by $e^{-\mathrm{i}\theta}$, $1$, and $e^{+\mathrm{i}\theta}$,
respectively. Only $F_{c,\downarrow\downarrow}$ matches $\chi_{C_{3z}}$
and can remain nonzero at each Matsubara frequency; by the conjugate
relation, the hole--electron anomalous block is likewise restricted to
its $\downarrow\downarrow$ entry (matching
$\chi_{C_{3z}}^*=e^{-\mathrm{i}\theta}$). Meanwhile, the
phase-independent normal self-energy $G_c$ obeys
$U_{C_{3z}}G_cU_{C_{3z}}^\dagger=G_c$, so its off-diagonal spin entries
acquire phases $e^{\pm\mathrm{i}\theta}$ and vanish; the conjugate
condition makes the hole normal block spin-diagonal as well.

After integrating out the sample, $\phi$ enters the tip effective
action solely through these $\downarrow\downarrow$ anomalous entries,
multiplying the electron--hole block by $e^{\mathrm{i}\phi}$ and the
hole--electron block by $e^{-\mathrm{i}\phi}$. Rotating the tip spin
basis by $\exp(-\mathrm{i}\alpha\sigma_z/2)$ leaves both the
spin-diagonal normal blocks and the singlet tip gap invariant (the
opposite spin phases cancel in $\mathrm{i}\sigma_y$), while shifting
the $\downarrow\downarrow$ factors to $e^{\pm\mathrm{i}(\phi+\alpha)}$.
Because the tip actions at $\phi$ and $\phi+\alpha$ are unitarily
equivalent for any $\alpha$, the free energy is independent of $\phi$,
and every harmonic---including the $C_{3z}$-allowed $J_3$---vanishes at
atomic sites in the single-mode model.
\end{itemize}

\subsection{Rashba-coupling parity and singlet--triplet comparison}
A spin-only $C_{2z}$ rotation reverses the Rashba hopping
($\lambda\to -\lambda$) and negates either equal-spin gap while leaving
the spin-independent contact and singlet tip invariant. This imposes
the exact parity relation
\begin{equation}
 J_n(\bm{r};-\lambda)=(-1)^n J_n(\bm{r};\lambda),
 \label{eq:rashba-parity}
\end{equation}
so wherever Eq.~\eqref{eq:selection} of the main text allows $J_1$, it scales linearly
with weak Rashba coupling $\lambda$.

To quantify the similarity of normalized maps sharing the same total
representation, we compare the $E_2$ singlet at $\lambda=0$ in
Fig.~\ref{fig:honey}(h) with the $E_2$ triplet at $\lambda=0.01t$ in Fig.~\ref{fig:soc}(b) on the
common Cartesian grid. Dividing each $|J_1(\bm{r})|$ map by its own
peak yields a maximum pointwise difference of only $6.6\times 10^{-4}$,
even though the unnormalized singlet peak is roughly $64$ times larger.

\section{The second harmonic of \textit{f}-wave triplets}
\label{sec:f-triplets}
The sublattice commutator criterion of Sec.~\ref{sec:contact} cleanly
separates the two $S_z=0$ $f$-wave triplets on the honeycomb lattice at
zero SOC.

\begin{figure}[ht]
 \centering
 \includegraphics[width=0.39\textwidth]{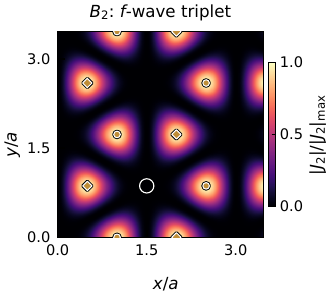}
 \caption{Second Josephson harmonic for the nearest-neighbor $B_2$
 triplet at zero SOC. The map shows $|J_2|$ normalized by its peak
 value $8.75\times 10^{-14}t$. The open circle marks a hexagon center;
 filled circles and diamonds mark $A$ and $B$ sites.}
 \label{fig:f-triplet}
\end{figure}

\paragraph{Nearest-neighbor $B_2$ triplet.}
The nearest-neighbor $AB$ triplet
$D_z=\Delta_0\mathcal{T}[\gamma]/\sqrt{3}$ has total $B_2$ symmetry
($B_1$ orbital $\otimes$ $A_2$ spin). Its commutator $[h,D_z]$ is
proportional to $|\gamma|^2\tau_z$, generating an odd-frequency triplet
amplitude with opposite signs on $A$ and $B$. Near the atomic sites,
unequal sublattice weights leave $F_c$ finite and produce the $|J_2|$
pattern in Fig.~\ref{fig:f-triplet}. At the hexagon center, $C_{2z}$
exchanges $A$ and $B$ and reverses the gap ($\chi_{C_{2z}}=-1$);
although Eq.~\eqref{eq:selection} of the main text permits $J_2$ because
$\chi_{C_{2z}}^2=1$, Eq.~\eqref{eq:contact-symmetry} forces $F_c=0$ at
every frequency, yielding a single-mode projection zero ($J_2=0$) at
the center.

\paragraph{Same-sublattice $B_1$ triplet.}
Using the odd second-neighbor $B_2$ orbital harmonic,
\begin{equation}
 u_o(\bm{k})=\sqrt{\frac{2}{3}}
 \left[-\sin(\bm{k}\cdot\bm{a}_1)
       -\sin[\bm{k}\cdot(\bm{a}_2-\bm{a}_1)]
       +\sin(\bm{k}\cdot\bm{a}_2)\right],
 \label{eq:fo}
\end{equation}
the same-sublattice $f$-wave state $D_z=\Delta_0 u_o(\bm{k})\tau_0$ has
total $B_1$ symmetry ($B_2$ orbital $\otimes$ $A_2$ spin). Because
$\tau_0$ commutes with the spin-independent normal Hamiltonian in
sublattice space, its anomalous propagator is strictly even in
frequency. Equation~\eqref{eq:triplet-projection} then gives $F_c=0$
everywhere, suppressing every Josephson harmonic for this contact.

\begin{figure}[ht]
 \centering
 \includegraphics[width=0.76\textwidth]{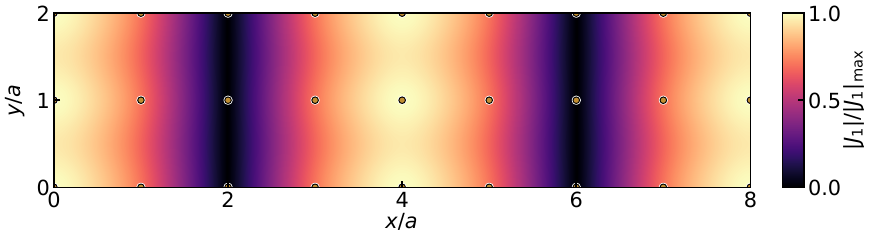}
 \caption[First-harmonic magnitude for the square-lattice s-wave PDW]{First-harmonic magnitude $|J_1(\bm{r})|/|J_1|_{\max}$ for the on-site
 spin-singlet $s$-wave PDW in Eq.~\eqref{eq:square-pdw-gap} on the
 square lattice ($\Delta_{\mathrm{P}}=0.05t$, same normal-state, tip,
 and contact parameters as Fig.~\ref{fig:square} of the main text, unfolded
 $2048\times 2048$ momentum mesh). The scan spans one $8a$ period along
 $x$. Gold circles mark lattice sites. Vertical reflections at $x=2a$
 and $x=6a$ enforce the dark nodal lines ($J_1=0$), while half-period
 translation by $4a$ reverses the sign of $J_1$ and leaves $|J_1|$
 unchanged.}
 \label{fig:square-pdw}
\end{figure}

\begingroup
\section{Selection rules for a pair-density wave}
\label{sec:pdw}
Although a pair-density-wave (PDW) state breaks elementary lattice
translations, the symmetry framework of the main text extends directly
to any residual normal-state junction symmetry $g$ that transforms the
entire modulated pair potential by a uniform phase,
$g:\Delta\to e^{\mathrm{i}\theta_g}\Delta$. Two classes of operations
constrain the Josephson harmonics:
\begin{enumerate}
 \item \textit{Residual point-group operations fixing a tip position
 $\bm{r}_0$:} Eq.~\eqref{eq:selection} of the main text applies directly, forbidding all
 harmonics with $\chi_g^n\neq 1$ at $\bm{r}_0$.
 \item \textit{Fractional translations (or glide operations)
 $g\bm{r}=\bm{r}+\bm{t}$:} Translating the tip by $\bm{t}$ reproduces the
 same junction up to a phase shift $\theta_g$ in $\phi$, giving the
 nonlocal harmonic relation
 \begin{equation}
  J_n(\bm{r}+\bm{t})=e^{\mathrm{i}n\theta_g}J_n(\bm{r}).
  \label{eq:pdw-general}
 \end{equation}
\end{enumerate}

To illustrate both constraints, we consider an on-site spin-singlet
$s$-wave PDW on the square lattice with period $8a$ along $x$.
The modulated on-site pair potential at lattice site $i$ is
\begin{equation}
 \Delta_i=\Delta_{\mathrm{P}}\cos\!\left(\frac{\pi x_i}{4a}\right),
 \label{eq:square-pdw-gap}
\end{equation}
where $x_i$ is the $x$ coordinate of site $i$ measured from a lattice
site and $\Delta_{\mathrm{P}}=\Delta_0=0.05t$ (reproducing the uniform
$s$-wave gap $\Psi(\bm{k})=\Delta_0$ of Fig.~\ref{fig:square}(a) in the uniform limit).
We evaluate the $O(W^2)$ first harmonic $J_1(\bm{r})$ using the same
square-lattice normal-state, tip, and contact parameters as Fig.~\ref{fig:square} of
the main text on an unfolded $2048\times 2048$ momentum mesh, obtaining
the normalized map in Fig.~\ref{fig:square-pdw}.

Whereas the uniform $s$-wave state in Fig.~\ref{fig:square}(a) of the main text is
fully symmetric and has no symmetry-enforced zeros, the unidirectional
PDW modulation introduces odd mirror symmetries. Specifically, vertical
reflections across $x_0=2a$ and $x_0=6a$ send $x_i\mapsto 2x_0-x_i$ and
reverse the cosine ($\chi_g=-1$). Equation~\eqref{eq:selection} of the main text
therefore enforces $J_{2m+1}(x_0,y)=0$ for every $y$, producing the dark
vertical nodal lines in Fig.~\ref{fig:square-pdw}. In addition,
half-period translation by $4a$ along $x$ reverses $\Delta_i$
($\theta_g=\pi$), so Eq.~\eqref{eq:pdw-general} yields
\begin{equation}
 J_n(x+4a,y)=(-1)^n J_n(x,y).
 \label{eq:square-pdw-half}
\end{equation}
For $n=1$, $J_1$ peaks at the antinode sites along $x=0$ and $x=4a$
with opposite signs, so $J_1$ reverses sign every $4a$ while $|J_1|$
repeats with period $4a$ across one $8a$ wavelength of the PDW.
\endgroup

\clearpage
\begingroup
\section{Summary of symmetry selection rules}
\label{sec:summary-table}
Table~\ref{tab:selection-summary} compiles the contact-independent
symmetry selection rules [Eq.~\eqref{eq:selection} of the main text] for all pairing
states examined in Figs.~\ref{fig:square}--\ref{fig:soc} of the main text and Sec.~\ref{sec:f-triplets},
together with footnotes indicating the additional zeros enforced by the
single-mode tunneling contact [Eq.~\eqref{eq:contact-symmetry} and
Sec.~\ref{sec:soc}].
\endgroup

\begin{table}[htbp]
 \centering\small
 \caption[Summary of symmetry selection rules]{Summary of symmetry selection rules for the pairing states in
 Figs.~\ref{fig:square}--\ref{fig:soc} of the main text and Sec.~\ref{sec:f-triplets} with a
 conventional spin-singlet $s$-wave tip. Each symmetry operation must
 preserve the tunneling contact at the indicated tip position; where
 multiple rows apply to the same position, all constraints hold
 simultaneously.}
 \label{tab:selection-summary}
 \setlength{\tabcolsep}{4pt}\renewcommand{\arraystretch}{1.15}
 \begin{tabular}{@{}p{0.23\linewidth}p{0.48\linewidth}cc@{}}
 \toprule
 \textbf{Pairing state} & \textbf{Tip position and symmetry} & \textbf{Forbidden $n$} & \textbf{Lowest allowed}\\
 \midrule
 \multicolumn{4}{@{}l}{\textit{Spin singlets, zero SOC}}\\
 $A_1$ [Figs.~\ref{fig:square}(a), \ref{fig:honey}(a)] & Anywhere (fully symmetric) & none & $J_1$\\
 Square $A_2$ [Fig.~\ref{fig:square}(b)] & Axial ($\sigma_v$) and diagonal ($\sigma_d$) mirror lines & odd & $J_2$\\
 Square $B_1$, $B_2$ [Figs.~\ref{fig:square}(c,d)] & $\sigma_d$ ($B_1$) or $\sigma_v$ ($B_2$) mirrors; sites and plaquette centers ($C_{4z}$) & odd & $J_2$\\
 Honeycomb $A_2$ [Fig.~\ref{fig:honey}(b)] & Both mirror families ($\sigma_v$ and $\sigma_d$) & odd & $J_2$\\
 Honeycomb $B_1$, $B_2$ [Figs.~\ref{fig:honey}(c,d)] & $\sigma_d$ ($B_1$) or $\sigma_v$ ($B_2$) mirrors; hexagon ($C_{6z}$) and bond ($C_{2z}$) centers & odd & $J_2$\\
 Real $E_1$ [Fig.~\ref{fig:honey}(e)] & Vertical $\sigma_d$ lines; hexagon and bond centers ($C_{2z}$) & odd & $J_2$\\
 Chiral $E_1$ [Fig.~\ref{fig:honey}(f)] & Hexagon centers ($C_{6z}$) & $n\bmod 6\ne 0$ & $J_6$\\
                          & Atomic sites ($C_{3z}$) & $n\bmod 3\ne 0$ & $J_3$\\
                          & Bond midpoints ($C_{2z}$) & odd & $J_2$\\
 Real $E_2$ [Fig.~\ref{fig:honey}(g)] & No symmetry-enforced zeros (mirror-even component) & none & $J_1$\\
 Chiral $E_2$ [Fig.~\ref{fig:honey}(h)] & Hexagon centers ($C_{6z}$) and atomic sites ($C_{3z}$) & $n\bmod 3\ne 0$ & $J_3$\\
 \midrule
 \multicolumn{4}{@{}l}{\textit{Spin triplets, zero SOC}}\\
 \raggedright Coplanar $\bm{d}$ (unpolarized / partially polarized) & Anywhere (spin-only $C_2$ reversing $\bm{d}$) & odd & $J_2$\\
 Fully spin-polarized & Anywhere (continuous spin rotation about polarization axis) & all & none\\
 \raggedright $p_x$ [Fig.~\ref{fig:triplets}(a)] and chiral $p$ [Fig.~\ref{fig:triplets}(b)] & Bond midpoints ($C_{2z}$, both); vertical $\sigma_d$ ($p_x$)$^\dagger$ & odd & $J_2^\dagger$\\
 Chiral $p$ [Fig.~\ref{fig:triplets}(b)] & Hexagon centers ($C_{6z}$ alone) & $n\bmod 6\ne 0$ & $J_6$\\
                        & Atomic sites ($C_{3z}$ combined with spin-only $C_2$) & $n\bmod 6\ne 0$ & $J_6$\\
 NN $B_2$ $f$-wave [Fig.~\ref{fig:f-triplet}] & Anywhere (spin-only $C_2$); hexagon centers ($C_{2z}$)$^\dagger$ & odd & $J_2^\dagger$\\
 Square $p$-wave; NNN $B_1$ $f$-wave & \raggedright Anywhere (spin-only $C_2$); $F_c=0$ everywhere in single-mode model$^\dagger$ & odd & $J_2^\dagger$\\
 \midrule
 \multicolumn{4}{@{}l}{\textit{Fully polarized chiral triplets, finite Rashba SOC}}\\
 $\downarrow\downarrow$ ($A_1\oplus A_2$) [Fig.~\ref{fig:soc}(a)] & Hexagon centers ($C_{6z}$) and sites ($C_{3z}$), total rotation phase $1$ & none & $J_1$\\
 $\uparrow\uparrow$ (chiral $E_2$) [Fig.~\ref{fig:soc}(b)] & Hexagon centers ($C_{6z}$) and atomic sites ($C_{3z}$)$^\ddagger$ & $n\bmod 3\ne 0$ & $J_3^\ddagger$\\
 \bottomrule
 \end{tabular}
 \vspace{0.35em}
 \begin{minipage}{\linewidth}\footnotesize\raggedright
 $^\dagger$Within the invariant single-mode tip model at zero SOC, any purely spatial operation with $\chi_g\neq 1$ enforces $F_c=0$ at its fixed positions [Eq.~\eqref{eq:contact-symmetry}], suppressing even the symmetry-allowed $J_2$ on the vertical $\sigma_d$ line of Fig.~\ref{fig:triplets}(a), at the bond midpoints of Figs.~\ref{fig:triplets}(a,b), and at the hexagon center of Fig.~\ref{fig:f-triplet}; for the clean square-lattice odd-parity triplets and the same-sublattice $B_1$ $f$-wave triplet, even-frequency cancellation forces $F_c=0$ throughout the scan (Secs.~\ref{sec:contact} and \ref{sec:f-triplets}).\\
 $^\ddagger$At finite Rashba SOC, the spin structure of the single-mode contact in Fig.~\ref{fig:soc}(b) eliminates even the rotation-allowed $J_3$ at hexagon centers and atomic sites (Sec.~\ref{sec:soc}).
 \end{minipage}
\end{table}

\end{document}